\documentclass[preprint,aps,onecolumn,nofootinbib]{revtex4-2}

\usepackage{amsmath}
\usepackage{amssymb}
\usepackage{graphicx}
\usepackage{bm}
\usepackage{hyperref}
\usepackage{orcidlink}

\begin{document}

% Title
\title{First principles approach to classical non-conservative gravity}
% Authors
\author{Biswajit Sana\orcidlink{0009-0001-5130-8924}}
\email{biswajit\_2421ph21@iitp.ac.in}
\affiliation{Department of Physics, Indian Institute of Technology Patna, Patna, Bihar 801106, India }

\author{Anjani Kumar\orcidlink{0009-0002-4582-9907}}
\email{anjani.kumar@students.iiserpune.ac.in}
\affiliation{Department of Physics, Indian Institute of Science Education and Research Pune,
Pune 411008, India}
\affiliation{Department of Physics, Indian Institute of Technology Patna, Patna, Bihar 801106, India }

\author{Sandeep Aashish\orcidlink{0000-0003-1316-5966}}
\email{aashish@iitp.ac.in}
\affiliation{Department of Physics, Indian Institute of Technology Patna, Patna, Bihar 801106, India }

% Date
\date{\today}
% Title and abstract
\begin{abstract}
We develop a first principles approach to classical non-conservative gravity using the doubled variables formalism developed by Galley. The perturbation theory for classical fields in this formalism is examined and it is shown that the first order perturbations can be treated with the doubled variables approach independently of the background fields. As a first application to gravity, we derive the Einstein field equation for a toy model of gravity minimally coupled to a scalar field that includes an additional non-conservative term at the first order of perturbation. Due to the perturbative treatment, in this toy model the background order dynamics remains identical to standard GR while the nonconservative effects are limited to first order, thus avoiding additional assumptions of past works.
\end{abstract}

\maketitle

\newpage

%------------------------------------------------
\section{Introduction}
%------------------------------------------------

General Relativity provides a framework for describing gravitational phenomena at cosmological scales and has remained consistent with several experimental and observational tests over several decades, although unable to explain certain fundamental issues like the cosmological constant, dark energy, dark matter, and also the singularity problem. In General Relativity, the local conservation of energy-momentum is incorporated into the field equations through the contracted Bianchi identity, which requires the covariant divergence of the energy-momentum tensor to vanish. This condition is commonly motivated by the equivalence principle, which allows the conservation law established in the Special Relativity to be extended locally to a curved spacetime. However, since this extension has not been independently verified by direct experimental observations in curved spacetime, its underlying assumption remains open to scrutiny\cite{Rastall:1972swe, Misner:1973prb, Schutz:1985jx}. 
\par
The homogeneity and isotropy of the universe lead to the FLRW metric, which is explicitly time-dependent. Consequently, spacetime generally does not admit a global timelike Killing vector, making the definition of a globally conserved energy non-trivial\cite{Carroll:2004st}. Furthermore, observations of the accelerated expansion of the universe have motivated the introduction of dark energy. These considerations raise two fundamental possibilities: either the universe contains yet-undetected forms of matter or fields that account for these observations, or General Relativity (GR) is insufficient to describe the underlying gravitational phenomena\cite{Fabris:2017msx}. These considerations motivate the investigation of alternative theories of gravity that may provide a more comprehensive description of the universe.
\par 
Accordingly, various modified theories of gravity have been proposed by introducing modifications to either the Einstein–Hilbert action or the matter action. However, certain formulations suffer from fundamental instabilities\cite{Kainulainen:2008pr,BeltranJimenez:2020sqf,Delhom:2022vae} and are observationally constrained \cite{Baker:2017hug,Ezquiaga:2017ekz,Kumar:2022nvf,Pardo:2026apx,Lglois:2017dyl}. An alternative avenue is to investigate gravitational theories within the framework of non-conservative dynamics. Although non-conservative gravity has been explored through various frameworks\cite{Velten:2021xxw}, these approaches generally have a non-vanishing covariant divergence term of the Einstein field equation, reflecting the departure from the conventional energy-momentum conservation law.
\par
 To explain dark energy and the cosmological constant, there are some non-conservative theories of gravity in both classical and quantum scenarios  \cite {Pellecchia:2026pwb, Perez:2017krv, Paiva:2021kuk, Lazo:2017udy, Josset:2016vrq}. Some phenomenological non-conservative gravity models can also be found \cite{Rastall:1972swe,Vanzella:2022xds,Smalley:1974gn,Smalley:1975ry}, where the divergence of the energy-momentum tensor in curved space-time is relaxed; among them, Rastall gravity is one of the most widely studied models in cosmology, especially for compact objects\cite{Heydarzade:2017wxu,Batista:2011nu,Moradpour:2017shy,Moradpour:2017ycq,Moradpour:2015ymo,Mota:2019zln}. Alongside these theoretical predictions, the model has some observational support in cosmology\cite{Mohebi:2025eqi}. However, such non-conservative models are still subject to debate \cite{Visser:2017gpz,Lindblom1982,Darabi:2017coc} and are not widely accepted owing to the ad-hoc approach, wherein their field equations cannot be derived from an action using the variational principle. 
 
 Several attempts to formulate non-conservative gravity theory from a Lagrangian exist in the literature \cite{Smalley:1984job, Pereira:2026rfw, Lazo:2017udy, DeMoraes:2019mef} . A non-conservative gravity model within the Herglotz action-dependent variational framework \cite{Lazo2018} by introducing vector fields, which gives rise to an additional term with non-vanishing divergence in the field equation\cite{Paiva:2021kuk, Lazo:2017udy}. In both the action-dependent Lagrangian formalism and the recently proposed Lagrangian formulation of Rastall gravity \cite{Pereira:2026rfw}, non-conservative effects are introduced through the inclusion of a prescribed non-dynamical background vector field in the Lagrangian density without physical interpretation. Introducing the background vector field creates a preferred direction, which consequently breaks diffeomorphism invariance. Also, an interesting model of non-conservative gravity is Unimodular gravity \cite{Fabris:2021atr,Carballo-Rubio:2022ofy,Alvarez:2023utn, Alvarez:2023eqo,Pellecchia:2026pwb, Daouda:2018kuo}, in which the cosmological constant emerges naturally at the expense of restricting the full diffeomorphism symmetry of General Relativity.
\par
In recent literature, a classical action principle for dissipative systems has been developed by Galley\cite{Galley:2012hx, Galley:2014wla} using a doubled variables approach, and its application can be found in gravity \cite{Galley:2012qs,ha}. Our attempt is to propose a first-principles classical non-conservative theory of gravity using Galley's Doubled Variable approach. This theoretical framework is distinguished by its dynamical background, non-local behavior, and causal evolution contrary to past approaches.  
\par
The organization of this paper is as follows. Section~\ref{a} provides a brief overview of Galley's formalism, followed by the development of the perturbation-field method in Sec.~\ref{b}. Section~\ref{c} presents its application to gravity, and Sec.~\ref{d} concludes the paper.

%------------------------------------------------
\section{ Brief Review of Galley Formalism}
\label{a}
%------------------------------------------------
Developing a systematic framework to describe a dissipative system remains an open problem in classical mechanics. To address this problem, Galley proposed a classical theory of dissipative systems for both particle and field theory\cite{Galley:2012hx}\cite{Galley:2014wla}, inspired by the Schwinger-Keldysh or in-in Formalism
\cite{Schwinger:1960qe}\cite{Keldysh:1964ud} already developed in the quantum regime. To derive the equation of motion using the variational principle, both initial and final values are needed. However, in the case of an open system that exchanges energy with its environment, we may have information about the initial values, but the final values often remain unknown due to the system’s dissipative nature. As a result, the conventional Hamilton's principle fails to produce a valid equation of motion for the system. Galley's doubled variable approach can help us to overcome this issue by converting the boundary value problem into an initial value problem. In this formalism, we simply double every physical dynamical degree of freedom and consider them two independent histories of the system to study their dynamical evolution, and then the physical degrees of freedom are restored again by applying some plausible condition.

\subsection{Point Particle Dynamics}
Consider a dynamical system described by $N$ generalized coordinates $\mathbf{q}=\{q_i\}_{i=1}^{N} $ and velocities, $ \dot{\mathbf{q}}=\{\dot q_i\}_{i=1}^{N}$. In the doubled variable formalism, two virtual copies of each of the dynamical variables, $\mathbf{q}\rightarrow(\mathbf{q}_1,\mathbf{q}_2)$, $\dot{\mathbf{q}}\rightarrow (\dot{\mathbf{q}}_1,\dot{\mathbf{q}}_2)$ are introduced and varied independently as $\mathbf{q}_{1,2}(t,\epsilon) = \mathbf{q}_{1,2}(t,0)
    +\epsilon\boldsymbol{\eta}_{1,2}(t)$, $\epsilon  << 1$, where $\boldsymbol{\eta}_{1,2}(t)$ represent
arbitrary virtual displacements. The variations satisfy the initial conditions $\boldsymbol{\eta}_{1,2}(t_i)=0$, and the equality conditions $\mathbf{q}_1(t_f)=\mathbf{q}_2(t_f), \dot{\mathbf{q}}_1(t_f)=\dot{\mathbf{q}}_2(t_f)$ are required so that the boundary term vanishes.
The action in the doubled variable formalism is defined as, 
\begin{equation}
    S[\mathbf{q}_1,\mathbf{q}_2]
    =
    \int_{t_i}^{t_f}dt\,
    \left[
    L(\mathbf{q}_1,\dot{\mathbf{q}}_1)
    -
    L(\mathbf{q}_2,\dot{\mathbf{q}}_2)
    +
    K(\mathbf{q}_1,\mathbf{q}_2,
      \dot{\mathbf{q}}_1,\dot{\mathbf{q}}_2;t)
    \right].
\end{equation}

Here, $L$ is the ordinary Lagrangian, while $K$ is the functional of both virtual paths describing the nonconservative effect, which can be derived by integrating out some degrees of freedom when the complete configuration of the system is known; otherwise, it may also be constructed. The physics of the doubled variable formalism becomes more explicit when we use $\pm$ basis defined as, 
\begin{equation}
    \mathbf{q}_+
    =
    \frac{\mathbf{q}_1+\mathbf{q}_2}{2},
    \qquad
    \mathbf{q}_-
    =
    \mathbf{q}_1-\mathbf{q}_2.
\end{equation}
In terms of these variables, the new Lagrangian is defined as $ \Lambda(\mathbf{q}_{\pm},\dot{\mathbf{q}}_{\pm})$ and the conjugate momenta by $ \boldsymbol{\pi}_{\pm}  = \frac{\partial\Lambda} {\partial\dot{\mathbf{q}}_{\mp}}$. Applying the variational principle, $ \delta S=0 $, we obtain the following.
\begin{equation}
\begin{aligned}
    0 = \int_{t_i}^{t_f}dt\left[\boldsymbol{\eta}_+\cdot\left(\frac{\partial\Lambda}{\partial\mathbf{q}_+}-\frac{d\boldsymbol{\pi}_-}{dt}
    \right)_{\epsilon = 0}
    \right.
    +
    \boldsymbol{\eta}_-
    \cdot
    \left(
    \frac{\partial\Lambda}{\partial\mathbf{q}_-}
    -
    \frac{d\boldsymbol{\pi}_+}{dt}
    \right)_{\epsilon = 0}
    \nonumber \quad+
    \left[
    \boldsymbol{\eta}_+
    \cdot\boldsymbol{\pi}_-
    +
    \boldsymbol{\eta}_-
    \cdot\boldsymbol{\pi}_+
    \right]_{t_i}^{t_f}.
\end{aligned}
\end{equation}
Using the initial $(\boldsymbol\eta_{\pm}(t_{i}) = 0)$ and equality $(\boldsymbol\eta_{-}(t_{f}) = 0 \ and \ \boldsymbol\pi_{-}(t_f) = 0)$ conditions, the
equations of motion become ${\frac{d\boldsymbol{\pi}_{\mp}}{dt} = \frac{\partial\Lambda}{\partial\mathbf{q}_{\pm}} }$ and the physical limit condition is applied: $ \mathbf{q}_1=\mathbf{q}_2=\mathbf{q}, \mathbf{q}_-\rightarrow0, \mathbf{q}_+\rightarrow\mathbf{q}$, to recover the physical equation of motion, 
\begin{equation}
    {
    \frac{d}{dt}
    \frac{\partial L}{\partial\dot{\mathbf{q}}}
    -
    \frac{\partial L}{\partial\mathbf{q}}
    =
    \left[
    \frac{\partial K}{\partial\mathbf{q}_-}
    -
    \frac{d}{dt}
    \frac{\partial K}{\partial\dot{\mathbf{q}}_-}
    \right]_{\mathrm{PL}}
    } = Q.
\end{equation}

This is the generalized Euler--Lagrange equation
for a nonconservative system. When $K=0$, it reduces
to the usual Euler--Lagrange equation for a conservative system. Where $K$ is termed as nonconservative potential, and the $ Q$ term is referred as the generalized force in classical mechanics\cite{goldstein2002classical}.

\subsection{Classical Field Theory}
Having described the doubled variable formalism for particle systems, it is straightforward to extend this formalism for classical field theory. Let's consider a dynamical system described by $N$ fields $\boldsymbol{\phi}=\{\phi^i\}_{i=1}^{N}$. According to the formalism we will double the field $\boldsymbol\phi \rightarrow (\boldsymbol\phi_1,\boldsymbol\phi_2)$ and vary each of them as $\boldsymbol\phi_{1,2}(x^\mu) \to \boldsymbol\phi_{1,2}(x^\mu,\epsilon) = \boldsymbol\phi_{1,2}(x^\mu,0) + \epsilon\boldsymbol\xi_{1,2}(x^\mu)$. 
The action for doubled variables in a spacetime volume $\mathcal{V} = T \times V$ is given by:
\begin{equation}
\mathcal{S}[\boldsymbol\phi_{1,2}] = \int_{t_i}^{t_f} dt \int_V d^3x \, \mathfrak{L}[\boldsymbol\phi_{1,2}, \partial_\mu \boldsymbol\phi_{1,2}, x^\mu] = \int_{\mathcal{V}} d^4x \, \mathfrak{L}[\boldsymbol\phi_{1,2}, \partial_\mu \boldsymbol\phi_{1,2}, x^\mu].
\end{equation}
Here $\mathfrak{L}$ is 
\begin{equation}
\mathfrak{L}[\boldsymbol\phi_{(1,2)}, \partial_\mu \boldsymbol\phi_{(1,2)}, x^\mu] = \mathcal{L}(\boldsymbol\phi_1, \partial_\mu \boldsymbol\phi_1, x^\mu) - \mathcal{L}(\boldsymbol\phi_2, \partial_\mu \boldsymbol\phi_2, x^\mu)
 + \mathcal{K}(\boldsymbol\phi_1, \boldsymbol\phi_2, \partial_\mu \boldsymbol\phi_1, \partial_\mu \boldsymbol\phi_2, x^\mu).
\end{equation}
Similarly, $\mathcal{L}$ and $\mathcal{K}$ are the Lagrangian and nonconservative term, respectively. The $\pm$ basis coordinates are defined via the linear combinations:
\begin{equation}
\boldsymbol\phi_+ = \frac{1}{2}(\boldsymbol\phi_1 + \boldsymbol\phi_2), \quad \boldsymbol\phi_- = \boldsymbol\phi_1 - \boldsymbol\phi_2.
\end{equation}

Expanding the action to first order in $\epsilon$ and performing integration by parts results in:
\begin{equation}
\label{action in 1,2 variable}
\mathcal{S} = \sum_{i=1}^{2}\int_{\mathcal{V}} d^4x \left\{ [\mathfrak{L}]_+ \epsilon \boldsymbol\xi_{i} \left[ \frac{\partial \mathfrak{L}}{\partial \boldsymbol\phi_{i}} - \partial_\mu \frac{\partial \mathfrak{L}}{\partial(\partial_\mu \boldsymbol\phi_{i})} \right]_{\epsilon = 0} \right\} + \epsilon \oint_{\partial \mathcal{V}} d\Sigma_\mu \frac{\partial\mathfrak{L}}{\partial(\partial_\mu \boldsymbol\phi_{i})} \boldsymbol\xi_{i} + \mathcal{O}(\epsilon^2),
\end{equation}
where $i$ represents both the field $\boldsymbol\phi_{(1,2)}$ and where $\partial V$ denotes the boundary enclosing the spacetime region $V$, and $d\Sigma_\mu$ represents the outward-directed surface element associated with this boundary.. The boundary term in Eq.(\ref{action in 1,2 variable}) in $\pm$ basis can be written as, 
\begin{equation}
\label{boundary term in +- variable}
\sum_{i=1}^{2}\oint_{\partial \mathcal{V}} d\Sigma_\mu \frac{\partial\mathfrak{L}}{\partial(\partial_\mu \boldsymbol\phi_{i})} \boldsymbol\xi_{i} = \int_V d^3x \left[ \boldsymbol\pi_{-} \boldsymbol\xi_+ + \boldsymbol\pi_{+} \boldsymbol\xi_- \right]_{t_i}^{t_f} \\
+ \int_{t_i}^{t_f} dt \oint_{\partial V} dS_i \left( \boldsymbol\Pi^i_{-} \boldsymbol\xi_+ + \boldsymbol\Pi^i_{+} \boldsymbol\xi_- \right).
\end{equation}
The current densities and canonical momenta are defined as:
\begin{align}
\boldsymbol\Pi_{+}^\mu &= \frac{\partial \mathfrak{L}}{\partial(\partial_\mu \boldsymbol\phi_-)}, \quad \boldsymbol\Pi_{-}^\mu = \frac{\partial\mathfrak{L}}{\partial(\partial_\mu \boldsymbol\phi_+)}, \\
\boldsymbol\pi_{\pm} &\equiv \boldsymbol\Pi_{\pm}^{0} = \frac{\partial \mathfrak{L}}{\partial(\partial_0 \boldsymbol\phi_{\mp})}.
\end{align}
The corresponding boundary conditions at the initial and final times are specified by:
\begin{align}
\boldsymbol\xi_-(t_i, \mathbf{x}) &= 0 = \boldsymbol\xi_+(t_i, \mathbf{x}), \\
\boldsymbol\xi_-(t_f, \mathbf{x}) &= 0 =\boldsymbol\pi_-(t_f, \mathbf{x}).
\end{align}
Using these two conditions, the spatial volume integral in equation Eq.(\ref{boundary term in +- variable}) will be zero, and we need two more conditions to vanish the surface integral over the spatial boundary as, 
\begin{align}
\boldsymbol\xi_1(t, \mathbf{x}_S) = \boldsymbol\xi_2(t, \mathbf{x}_S) &\longrightarrow \quad \boldsymbol\xi_-(t, \mathbf{x}_S) = 0, \\
\boldsymbol\Pi^i_{1}(t, \mathbf{x}_S) = \boldsymbol\Pi^i_{2}(t, \mathbf{x}_S) &\longrightarrow \quad \boldsymbol\Pi^i_{-}(t, \mathbf{x}_S) = 0.
\end{align}
Where $x_S$ is the coordinate on the surface of spatial boundary.
Now, varying the action $\big[\frac{\partial S}{\partial{\epsilon}}\big]_{\epsilon =0} = 0$ will give the equation of motion after applying the physical limit $(\boldsymbol\phi_+ = \boldsymbol\phi \ and \ \boldsymbol\phi_- = 0)$,
\begin{equation}
\label{euler lagrange equation with q term}
\partial_\mu \frac{\partial \mathcal{L}}{\partial(\partial_\mu \boldsymbol\phi)} - \frac{\partial \mathcal{L}}{\partial \boldsymbol\phi} = \left[ \frac{\partial \mathcal{K}}{\partial \boldsymbol\phi_-} - \partial_\mu \frac{\partial \mathcal{K}}{\partial(\partial_\mu \boldsymbol\phi_-)} \right]_{\mathrm{PL}} =: \mathcal{Q}.
\end{equation}

As an example, we will consider two relativistic scalar fields $\phi(x)$ and $\chi(x)$ that are coupled in flat spacetime. Let the action be,

\begin{equation}
\label{action of phi and chi with coupling phi^2chi}
S[\phi,\chi]
=
\int d^4x \left[
\frac{1}{2}\partial_\alpha\phi\,\partial^\alpha\phi
+
\frac{1}{2}\partial_\alpha\chi\,\partial^\alpha\chi
+
\frac{g}{2}\phi^2\chi
\right],
\end{equation}

where $g$ is the coupling constant and
$\eta_{\alpha\beta}=\mathrm{diag}(1,-1,-1,-1)$.

Using the formalism, both fields will be doubled and written in the $\pm$ basis. Varying wrt $\chi_{\mp}$ we get the equations of motion for $\chi_\pm$ are

\begin{equation}
{
\begin{aligned}
\Box\chi_+
&=
\frac{g}{2}\phi_+^2+\frac{g}{8}\phi_-^2,\\
\Box\chi_-
&=
g\phi_-\phi_+.
\end{aligned}
}
\end{equation}

where $\Box=\partial_\alpha\partial^\alpha$.
Using the Green's function above, the inhomogeneous equation can be solved, and the solutions are

\begin{equation}
\begin{aligned}
\chi_+(x)
=&\,
\chi^{(h)}(x)\\
&+
\int d^4y\,G_{\mathrm{ret}}(x-y)
\left[
\frac{g}{2}\phi_+^2(y)
+\frac{g}{8}\phi_-^2(y)
\right],
\end{aligned}
\end{equation}

\begin{equation}
\chi_-(x)
=
g\int d^4y\,
G_{\mathrm{adv}}(x-y)
\phi_-(y)\phi_+(y).
\end{equation}
In this formalism, the $+$ variable always evolves forward in time, and the $-$ variable evolves backward in time; that's why the solutions $\pm$ are written in terms of retarded and advanced Green's functions, respectively. Here the homogeneous solution for $\chi_-$ associated with the d'Alembertian operator vanishes upon imposing the trivial boundary condition at the final time. Before integrating out the  $\chi$ field the total system was closed (conserved) so the $\mathcal{K}$ term was zero but integrating out $\chi$
field will make the system open(dissipative). So now the new Lagrangian of the open system will be,
\begin{equation}
{
\mathcal{L}
=
\frac{1}{2}
\partial_\alpha\phi\,\partial^\alpha\phi
}
\end{equation}

and with an additional non zero $\mathcal{K}$ as,

\begin{equation}
{
\begin{aligned}
\mathcal{K}[\phi_\pm]
=&
\frac{g^2}{2}
\int d^4x\,d^4y\,
\phi_-(x)\phi_+(x)
G_{\mathrm{ret}}(x-y)\\
&\qquad\times
\left[
\phi_+^2(y)
+\frac{1}{4}\phi_-^2(y)
\right].
\end{aligned}
}
\end{equation}
The $\mathcal{K} $ term represents the contribution of the field that has been integrated out of the total system. Finally, varying the effective action with respect to
$\phi_-$ and taking the physical limit
$\phi_-\to 0$, $\phi_+\to\phi$, gives

\begin{equation}
\label{unperturbed field equation}
{
\Box\phi(x)
=
g\chi^{(h)}(x)\phi(x)
+
\frac{g^2}{2}\phi(x)
\int d^4y\,
G_{\mathrm{ret}}(x-y)\phi^2(y).
}
\end{equation}
From now onward, the functional dependence on y will be explicitly indicated in parentheses; otherwise,the function is understood to depend on x. 
%------------------------------------------------
\section{Perturbations in Doubled Variable Formalism}
\label{b}
%------------------------------------------------
Although doubled variable formalism is used for dissipative systems, it may be difficult to apply it for a general coupling term. To see how this issue arises explicitly, let us consider a toy model of two scalar fields, namely the system field $\phi(x)$ coupled with the environment field $\chi(x)$ as $\phi^m\chi^n$, where m, n are positive integers. For simplicity, Galley took the coupling term for $n=1$\cite{Galley:2014wla}; but for $n>1$, the scenario will be complicated. To integrate out the environment field $\chi(x)$, the equations of motion would be coupled; as a consequence, we can't integrate out the environment field. Let's consider the action to be:
\begin{equation}
   \begin{aligned}
\label{}   
    S[\phi,\chi]
=
\int d^4x \left[
\frac{1}{2}\partial_\alpha\phi\,\partial^\alpha\phi
+
\frac{1}{2}\partial_\alpha\chi\,\partial^\alpha\chi
+
\frac{g}{2}\phi^m\chi^n
\right]. 
   \end{aligned} 
\end{equation}
Doubling the variables of the system and the environment field transforms the above action into the representation $\pm$ is,  
\begin{equation}
\begin{aligned}
S_{\pm} = \int d^4x \; \partial_{\mu}\phi_{+}\partial^{\mu}\phi_{-} + \partial_{\mu}\chi_{+}\partial^{\mu}\chi_{-} + \frac{g}{2}\sum_{i=0}^{m}\sum_{j=0}^{n}
(1-(-1)^{i+j})\binom{m}{i}\binom{n}{j}
\\ \left(\frac{\phi_-}{2}\right)^{i}
\phi_+^{m-i}
\left(\frac{\chi_-}{2}\right)^{j}
\chi_+^{n-j}.
\end{aligned}
\end{equation}
$\bigg( \; \bigg)$ denotes the combinatorial factor. The respective equations of motion for $\chi_{+}$ and $\chi_{-}$ are ,
\begin{equation}
\begin{aligned}
\square\chi_{+} - \frac{g}{4}\sum_{i=0}^{m}\sum_{j=0}^{n}
(1-(-1)^{i+j})\binom{m}{i}\binom{n}{j}
\left(\frac{\phi_-}{2}\right)^{i}
\phi_+^{m-i}
(j)\left(\frac{\chi_-}{2}\right)^{j-1}
\chi_+^{n-j} = 0,
\end{aligned}
\end{equation}
\begin{equation}
\begin{aligned}
\square\chi_{-}  - \frac{g}{2}\sum_{i=0}^{m}\sum_{j=0}^{n}
(1-(-1)^{i+j})\binom{m}{i}\binom{n}{j}
\left(\frac{\phi_-}{2}\right)^{i}
\phi_+^{m-i}
(n-j)\left(\frac{\chi_-}{2}\right)^{j}
\chi_+^{n-j-1} = 0.
\end{aligned}
\end{equation}

Since both equations are coupled in $\chi_{+}$ and $\chi_{-}$, it is not easy to identify a source term as a function of $\phi_{\pm}$ and independent of $\chi_{\pm}$.
\par
A similar problem arises when we apply doubled variable formalism to gravity. To show this, let's assume the gravitational field $g_{\mu\nu}$ (system) is minimally coupled to a scalar field $\phi(x)$ (environment). The action is:
\begin{equation} 
\label{eienstien hilbert action without matter}
S = \int d^4x \sqrt{-g} \left(\frac{2}{\kappa^2}R + \frac{1}{2} \partial_\mu \phi \partial^\mu \phi - \frac{1}{2} m^2 \phi^2  \right).
\end{equation}
Where $\kappa^2 = 32\pi G$. Using doubled variable formalism, we can write the above action of the environment field in the $1,2$ variables as,
\begin{equation}
    S_{(1,2)} = \int d^4x \big[\sqrt{-g_{(1)}} \big(\frac{1}{2}{g_{\mu\nu}}_{(1)} \partial^{\mu}\phi_{(1)}\partial^{\nu}\phi_{(1)} - m^2{\phi_{2}}^2 \big) -\sqrt{-g_{(2)}} \big(\frac{1}{2}{g_{\mu\nu}}_{(2)} \partial^{\mu}\phi_{(2)}\partial^{\nu}\phi_{(2)} - m^2{\phi_{2}}^2 \big)].
\end{equation}
For convenience, we will consider $\pm$ notation
\begin{equation}
{g_{\mu\nu}}_{(1)} = {g_{\mu\nu}}_{+}+\frac{{g_{\mu\nu}}_{-}}{2}, 
\end{equation}
\begin{equation}
{g_{\mu\nu}}_{(2)} = {g_{\mu\nu}}_{+}-\frac{{g_{\mu\nu}}_{-}}{2}.
\end{equation}
The expansion is truncated at linear order in the advanced variable, since higher-order contributions do not affect the equations of motion subject to the physical limit conditions. After the physical limit, only the retarded variable survives and represents the physical degrees of freedom. Therefore  retarded metric is used to construct the associated Levi-Civita connection, which in turn defines the covariant derivative and ensures that the metric compatibility condition, \(\nabla_\rho g_{\mu\nu+}=0\), is satisfied\cite{ha}. In the $\pm$ representation of the fields, the action for the environment field becomes,
\begin{equation}
\begin{aligned}
S_{\pm} = \int d^4x  \sqrt {-g_{+}}\bigg[ \big(g_{\mu\nu +}\partial^{\mu}\phi_{+}\partial^{\nu}\phi_{-} + \frac{1}{2}g_{\mu\nu -}\partial^{\mu}\phi_{+}\partial^{\nu}\phi_{+} + \frac{1}{8}g_{\mu\nu -}\partial^{\mu}\phi_{-}\partial^{\nu}\phi_{-} - m^2 \phi_{+}\phi_{-} \big)
\\ + \frac{g_{-}}{4} \big(g_{\mu\nu +} \partial^{\mu}\phi_{+}\partial^{\nu}\phi_{+}  +\frac{1}{4} g_{\mu\nu +}\partial^{\mu}\phi_{-}\partial^{\nu}\phi_{-}  + \frac{1}{2}g_{\mu\nu-}\partial^{\mu}\phi_{+}\partial^{\nu}\phi_{-} - m^2 \phi_{+}^2
 - \frac{1}{4}m^2\phi_{-}^2 \big)\bigg].
\end{aligned}
\end{equation}
Where $g_{+} = det( g_{\mu\nu+})$, $g_{-} = g^{\mu\nu}_{+}g_{\mu\nu-}$ and $g^{\mu\nu}_{-} = g^{\mu\alpha}_{+}g^{\nu\beta}_{+}g_{\alpha\beta-}$. Upon variation of the above action with respect to $\phi_{\mp}$ gives the equation of motion of $\phi_{\pm}$ respectively, 
\begin{equation}
\begin{aligned}
   \partial^{\nu}(\sqrt{-g_{+}}g_{\mu\nu+}\partial^{\mu}\phi_{+})  + \frac{1}{4}\partial^{\nu}  (\sqrt{-g_{+}}g_{\mu\nu-}\partial^{\mu}\phi_{-}) + \frac{1}{8}\partial^{\mu}(g_{\mu\nu+}\partial^{\nu}\phi_{-}\sqrt{-g_{+}}g_{-}) \\ +\frac{1}{8}\partial^{\nu}(\partial^{\mu}\phi_{+}g_{\mu\nu-}\sqrt{-g_{+}}g_{-})
   + \frac{1}{8}m^2 \sqrt{-g_{+}}g_{-}\phi_{-} + m^2 \sqrt{-g_{+}}\phi_{+} = 0,
\end{aligned}
\end{equation}
\begin{equation}
\begin{aligned}
\partial^{\mu}(\sqrt{-g_{+}}g_{\mu\nu +}\partial^{\nu}\phi_{-}) + \partial^{\mu}  (\partial^{\nu}\phi_{+}g_{\mu\nu-}\sqrt{-g_{+}}) + \frac{1}{2}\partial^{\mu}(\sqrt{-g_{+}}g_{-}\partial^{\nu}\phi_{+}g_{\mu\nu +})\\ +\frac{1}{8}\partial^{\mu}(\partial^{\nu}\phi_{-}g_{\mu\nu-}g_{-}\sqrt{-g_{+}}) 
+ m^2 \phi_{-}\sqrt{-g_{+}} + \frac{m^2}{2}\phi_+\sqrt{-g_+}g_- = 0.
\end{aligned}
\end{equation}
We noticed that both $\phi_{+}$ and $\phi_{-}$ are coupled in the equation of motion; consequently, it is difficult to find exact solution with a proper source term. 
\par
In this context, perturbation theory can provide an approximate method for analyzing coupled dynamical systems. To compare our perturbative approach with the nonperturbative approach, we will consider the simplified action Eq.(\ref{action of phi and chi with coupling phi^2chi}) taken by Galley \cite{Galley:2014wla} in field theory, then perturbing both the fields $\Phi =\bar{\phi} + \varphi $ and $\chi =\bar{\chi} + \psi$, the action up to second order in perturbation is,
\begin{equation}
\label{perturbation of phi chi action}
{
\begin{aligned}
    S[\bar{\phi} + \varphi ,\bar{\chi} + \psi] = \frac{1}{2} \int d^4x \Big[ \partial_{\alpha} \bar{\phi} \partial^{\alpha} \bar{\phi} + 2\partial_{\alpha} \bar{\phi} \partial^{\alpha} \varphi + \partial_{\alpha} \varphi \partial^{\alpha} \varphi + \partial_{\alpha} \bar{\chi} \partial^{\alpha} \bar{\chi} + 2\partial_{\alpha} \bar{\chi} \partial^{\alpha} \psi \\ + \partial_{\alpha} \psi \partial^{\alpha} \psi + g(\bar{\phi}^2 \bar{\chi} + \bar{\phi}^2 {\psi} + 2\bar{\phi}\bar{\chi}\varphi + 2\bar{\phi}\varphi\psi + \bar{\chi}\varphi^2  ) \Big].
    \end{aligned}
    }
\end{equation}
Here we considered the doubling of the perturbation of both the fields without doubling the background fields. As a result, the zeroth-order action will be unchanged. Therefore the first and second order action in the $\pm$ notation can be written as,
  \begin{equation}
  \label{first order action in phi chi +-}
  S_{\pm}^{(1)}= S^{(1)}[\bar{\phi} + \varphi_\pm , \bar{\chi} + \psi_\pm] = \int d^4x \left[\partial_{\alpha} \bar{\phi}\partial^{\alpha}\varphi_{-} \\ + \partial_{\alpha} \bar{\chi}\partial^{\alpha}\psi_{-} + g \bar{\phi}\bar{\chi}
\varphi_{-} + \frac{g}{2}\bar{\phi}^{2}\psi_{-} \right].
\end{equation}
\begin{equation}
\label{second order action in phi chi +-}
     S_{\pm}^{(2)}= S^{(2)}[\bar{\phi} + \varphi_\pm , \bar{\chi} + \psi_\pm] = \int d^4x \big[\partial_{\alpha}\varphi_{-}\partial^{\alpha}\varphi_{+} \\ + \partial_{\alpha}\psi_{-}\partial^{\alpha}\psi_{+} + g \bar{\chi}\varphi_{-}\varphi_{+} + g \bar{\phi}\varphi_{+}\psi_{-} + g \bar{\phi}\varphi_{-}\psi_{+} \big].
\end{equation}
Variation with respect to $\psi_{-}$ of the first-order action Eq.(\ref{first order action in phi chi +-}) gives the equation of motion of the background environment field,
\begin{equation}
    \square \bar{\chi} = \frac{g}{2}\bar{\phi}^{2},
\end{equation}
and its solution is,
\begin{equation}
\label{solution of chi bar}
    \bar{\chi} = \bar{\chi}^{(h)} + \frac{g}{2} \int d^4y G_{ret}(x-y) \bar{\phi}^{2}(y).
\end{equation}
Where h represents the homogeneous solution, and the Green's function is taken as retarded $G_{ret}(x-y)$ to preserve causality. Substituting Eq.(\ref{solution of chi bar}) into Eq.(\ref{first order action in phi chi +-}), the first order effective action can be obtained,
\begin{equation}
{ S^{(1)}}_{eff} [\bar{\phi}, \varphi_{-}] = \int d^4x \bigg[\partial_{\alpha} \bar{\phi}\partial^{\alpha}\varphi_{-} + g\bar{\phi}\varphi_{-}(\bar{\chi}^{(h)} + \frac{g}{2} \int d^4y G_{ret}(x-y) \bar{\phi}^{2}(y))\bigg].
\end{equation}
Varying it with respect to $\varphi_{-}$ and applying the physical limit will give the background equation of motion for the system field,
\begin{equation}
\label{equation of phi bar}
    \square\bar\phi = g\bar\chi^{(h)}\bar\phi \;+ \frac{g^{2}}{2} \bar\phi\int d^4 y G_{ret}(x-y)\bar\phi^{2}(y).
\end{equation}

Similarly, varying the second-order action Eq.(\ref{second order action in phi chi +-}) with respect to $\psi_{\mp}$ will give the equations of motion for $\psi_{\pm}$, respectively, with desirable source terms,
 \begin{equation}
     \square\psi_{+} = g \bar{\phi}\varphi_{+} \quad ;  \quad
      \square\psi_{-} = g \bar{\phi}\varphi_{-}. 
 \end{equation}
The solution of the above inhomogeneous equation using the Green's function can be written as 
\begin{equation}
   \psi_{+}  = {{\psi}^{(h)}}_{+} + g\int d^4y G_{ret}(x-y)\bar{\phi}(y)\varphi_{+}(y) \quad ; \quad \psi_{-}  =  g\int d^4y G_{adv}(x-y)\bar{\phi}(y)\varphi_{-}(y).
\end{equation}
Replacing the solutions of $\bar\chi$ and $\psi{\pm}$ into the second-order action Eq.(\ref{second order action in phi chi +-}) gives the second-order effective action,
 \begin{equation}
{
 \begin{aligned}
    { S^{(2)}}_{eff} [\bar{\phi}, \varphi_{\pm}]=& \int d^4 x \bigg[\partial_{\alpha}\varphi_{+} \partial^{\alpha}\varphi_{-} + g \varphi_{+}\varphi_{-}\big(\bar{\chi}^{(h)} + \frac{g}{2} \int d^4y G_{ret}(x-y) \bar{\phi}^{2}(y)\big) 
    \\
    &+ g \bar{\phi}\varphi_{-}\big( {{\psi}^{(h)}}_{+} + g\int d^4y G_{ret}(x-y)\bar{\phi}(y)\varphi_{+}(y) \big)\bigg].
     \end{aligned}
     }
\end{equation}
Now, varying it with respect to $\varphi_{-}$ and taking the physical limit gives the equation of motion for $\varphi$,
\begin{equation}
\label{equation of var phi}
    \square \varphi = g\bar{\chi}^{(h)}\varphi + g{\psi}^{(h)}\bar\phi + \frac{g^{2}{\varphi}}{2}\int d^4 yG_{ret}(x-y)\bar\phi^{2}(y) \;+ g^{2}\bar\phi\int d^4 yG_{ret}(x-y)\bar\phi(y)\varphi(y).
\end{equation}
When Eq. (\ref{unperturbed field equation}) is perturbed in a similar manner, we observe that the background Eq.(\ref{equation of phi bar}) and the perturbation Eq.(\ref{equation of var phi}) exhibit identical expressions. Based on the above analysis, it is established that the perturbations can be treated with the doubled variables formalism independently of the background fields. Since no specific property of the scalar field is used, it is reasonable to assume that this could be applied to generic vector and tensor fields. 
\par
One might ask why only the perturbation fields are doubled, while the background fields are not. In this regard, we observe that other possible choices for doubling the variables lead to the same equations of motion for both the background field and the perturbation of the system field, given by Eq.(\ref{equation of phi bar}) and  Eq.(\ref{equation of var phi}), respectively. One particular case where both the background and the perturbations are doubled is shown in the Appendix \ref{appendix}.

%------------------------------------------------
\section{Application to Gravity}
\label{c}
%------------------------------------------------
The difficulty of integrating out the environment field was demonstrated, where no independent source term was identified. To get rid of this problem, we have shown that the perturbation method is compatible with the framework of the doubled variable formalism. The developed perturbative framework is next extended to the gravitational sector. Including the matter Lagrangian \(\mathcal{L}_{m}\), the action Eq.(\ref{eienstien hilbert action without matter}) can be expressed as,
\begin{equation}
S = S_g + S_{env} + S_m = \int d^4x \sqrt{-g} \left(\frac{2}{\kappa^2}R + \frac{1}{2} \partial_\mu \phi \partial^\mu \phi - \frac{1}{2} m^2 \phi^2  \; + \mathcal{L}_{m} \right) .
\end{equation}
For simplicity no coupling is assumed between the matter and environment field. Perturbing the metric as $g_{\mu\nu} = \bar{g}_{\mu\nu} + \kappa h_{\mu\nu}$, and expanding the Einstein-Hilbert action up to second order in the perturbation, we obtain,
\begin{equation}
\begin{aligned}
    S_{g} = \int d^4x \sqrt{-\bar{g}}\:\bigg[\frac{2}{\kappa^2}\: \bar{R} + \frac{2h_{\mu\nu}}{\kappa}\:\bigg(\frac{1}{2}\bar R \bar g^{\mu\nu} - \bar R^{\mu\nu} \bigg)\\-\frac{1}{2}\bar{\nabla}_{\alpha}h_{\mu\nu}\bar{\nabla}^{\alpha}h^{\mu\nu} + \frac{1}{2}\bar{\nabla}_{\mu}h\bar{\nabla}^{\mu}h + \bar{\nabla}^{\lambda}h_{\lambda\nu}\bar{\nabla}_{\mu}h^{\mu\nu}\\ - \bar{\nabla}_{\nu}h\bar{\nabla}_{\lambda}h^{\lambda\nu}
    + \bar R^{\mu\rho\nu\sigma} h_{\mu\nu} h_{\rho\sigma}
    + \bar g ^{\lambda\sigma} h_{\sigma\mu}\bar R^{\mu\nu} h_{\lambda\nu}\\ - \bar R ^{\mu\nu} h h_{\mu\nu} - {\frac{1}{2}\bar R}(\bar g^{\mu\rho} \bar g^{\nu\sigma}h_{\mu\nu}h_{\rho\sigma} - \frac{1}{2}h^2)\bigg].
\end{aligned}    
\end{equation}
Now perturbing both the fields $g_{\mu\nu} = \bar{g}_{\mu\nu} + \kappa h_{\mu\nu}$  and $ \phi = \bar\phi + \varphi $. The environment action up to second order is,
\begin{equation}
\begin{aligned}
S_{env}  = \int d^4 x \, \sqrt{-\bar g} \bigg[\left( \frac{1}{2} \partial_\mu \bar{\phi} \partial^\mu\bar{\phi} - \frac{1}{2} m^2 {\bar\phi}^2 \right) + \left(\partial_\mu \bar{\phi} \partial^\mu\varphi - m^2 {\bar\phi}\varphi \right) \\
-\frac{\kappa}{2} h_{\mu\nu}\left(\partial^\mu \bar{\phi} \partial^\nu\bar{\phi} -\frac{1}{2} \bar g^{\mu\nu} { \partial_\alpha {\bar{\phi} }}\partial^\alpha\bar{\phi} +\frac{1}{2} \bar g^{\mu\nu}m^2 {\bar\phi}^2 \right) \\+ \kappa^2(\frac{1}{2} h^{\mu\lambda}{h^{\nu}}_{\lambda} - \frac{1}{4}hh^{\mu\nu}) \partial_{\mu}\bar\phi  \partial_{\nu}\bar\phi
- \frac{\kappa^2}{8} (h^{\lambda\sigma}h_{\lambda\sigma} - \frac{1}{2}h^2)(\partial_{\mu}\bar\phi\partial^{\mu}\bar\phi -m^2{\bar\phi}^2) \\ + \frac{1}{2}(\partial_{\mu}\varphi\partial^{\mu}\varphi - m^2 {\varphi}^2)
-\frac{\kappa}{2} h_{\mu\nu}\bigg(2\partial^{\mu}\varphi\partial^{\nu}\bar\phi -\bar g^{\mu\nu}(\partial_{\mu}\bar\phi\partial^{\mu}\varphi - m^2 \bar\phi\varphi)\bigg).
\end{aligned}
\end{equation}
Similarly, the perturbing the matter field along with gravitational field, the perturbed matter action up to second order can be written as, 
\begin{equation}
S_m = \int d^4x \sqrt{-\bar{g}} \; \bigg[\mathcal{L}^{(0)}_m + \mathcal{L}^{(1)}_m + \mathcal{L}^{(2)}_m \bigg].
\end{equation}
Applying the doubled variable approach in the perturbation field method as developed in Section \ref{b}, the gravitational action $S_g$ in $\pm$ representation becomes, 
\begin{equation}
\begin{aligned}
 {S_{g}}_{(\pm)} = \int d^4x \sqrt{-{\bar g}}\: \bigg[\frac{2}{\kappa^2}\: \bar{R} + \frac{2h_{\mu\nu-}}{\kappa}\:\bigg(\frac{1}{2}\bar R \bar g^{\mu\nu} - \bar R^{\mu\nu}\bigg) -\bar{\nabla}_{\alpha}h_{\mu\nu+}\bar{\nabla}^{\alpha}h^{\mu\nu}{}_{-} + \bar{\nabla}_{\mu}h_{+}\bar{\nabla}^{\mu}h_{-}\\ + 2\bar{\nabla}^{\lambda}h_{\lambda\nu+}\bar{\nabla}_{\mu}h^{\mu\nu}{}_{-} - \bar{\nabla}_{\nu}h_{+}\bar{\nabla}_{\lambda}h^{\lambda\nu}{}_{-}  - \bar{\nabla}_{\nu}h_{-}\bar{\nabla}_{\lambda}h^{\lambda\nu}{}_{+}
    + 2\bar R^{\mu\rho\nu\sigma} h_{\mu\nu-} h_{\rho\sigma+}
    + 2\bar g ^{\lambda\sigma} h_{\sigma\mu+}\bar R^{\mu\nu} h_{\lambda\nu-}\\ - \bar R ^{\mu\nu} h_{+} h_{\mu\nu-} - \bar R ^{\mu\nu} h_{-} h_{\mu\nu+} - {\bar R}(\bar g^{\mu\rho} \bar g^{\nu\sigma}h_{\mu\nu+}h_{\rho\sigma-} - \frac{1}{4}h_{+}h_{-})\bigg].
\end{aligned}
\end{equation}
Also the environment action $S_{env}$ in $\pm$ representation will be,
\begin{equation}
\label{action of env in +- rep}
\begin{aligned}
{S_{env}}_{(\pm)}  = \int d^4 x \, \sqrt{-\bar g} \bigg[\left( \frac{1}{2} \partial_\mu \bar{\phi} \partial^\mu\bar{\phi} - \frac{1}{2} m^2 {\bar\phi}^2 \right) + \left(\partial_\mu \bar{\phi} \partial^\mu\varphi_{-} - m^2 {\bar\phi}\varphi_{-} \right) \\
-\frac{\kappa}{2} h_{\mu\nu-}\left(\partial^\mu \bar{\phi} \partial^\nu\bar{\phi} -\frac{1}{2} \bar g^{\mu\nu} { \partial_\alpha {\bar{\phi} }}\partial^\alpha\bar{\phi} +\frac{1}{2} \bar g^{\mu\nu}m^2 {\bar\phi}^2 \right)\\ 
+ \kappa^2(h^{\mu\lambda}{}_{+}{h^{\nu}}_{\lambda-} - \frac{1}{4}h_{+}h^{\mu\nu}{}_{-} - \frac{1}{4}h_{-}h^{\mu\nu}{}_{+}) \partial_{\mu}\bar\phi  \partial_{\nu}\bar\phi \\
- \frac{\kappa^2}{4} (h^{\lambda\sigma}{}_{+}h_{\lambda\sigma-} - \frac{1}{2}h_{+}h_{-})(\partial_{\mu}\bar\phi\partial^{\mu}\bar\phi -m^2{\bar\phi}^2) + \big(\partial_{\mu}\varphi_{+}\partial^{\mu}\varphi_{-}\\ - m^2 {\varphi}_{+}{\varphi}_{-}\big)
-\kappa h_{\mu\nu+}(\partial^{\mu}\varphi_{-}\partial^{\nu}\bar\phi) - \kappa h_{\mu\nu-}(\partial^{\mu}\varphi_{+}\partial^{\nu}\bar\phi)\\ +\frac{\kappa}{2}h_{+}\partial_\mu\bar\phi\partial^\mu\varphi_{-} + \frac{\kappa}{2}h_{-}\partial_\mu\bar\phi\partial^\mu\varphi_{+} - \frac{\kappa}{2}h_{+}m^2\bar\phi\varphi_{-} - \frac{\kappa}{2}h_{-}m^2\bar\phi\varphi_{+}\bigg].    
\end{aligned}    
\end{equation}
And the matter action $S_m$ in $\pm$ notation is defined as, 
\begin{equation}
S_{m(\pm)} = \int d^4x \sqrt{-\bar{g}} \; \bigg[\mathcal{L}^{(0)}_{m} + \mathcal{L}^{(1)}_{m(\pm)} + \mathcal{L}^{(2)}_{m(\pm)} \bigg].
\end{equation}
As discussed earlier, we only double the perturbation of the matter field without doubling the background field, as the perturbations can be treated independently of the background; consequently, the zeroth-order action will remain unchanged. Upon variation of action Eq.(\ref{action of env in +- rep}) with respect to $\varphi_{\mp}$ will give the equation of motion of $\bar{\phi}$ and $\varphi_{\pm}$ respectively,   
\begin{equation}
\label{equation of phi bar in curved spacetime}
\bar\nabla_\mu\bar\nabla^\mu\bar\phi + m^2\bar\phi = \bar\square\bar\phi + m^2\bar\phi = 0,
\end{equation}
\begin{equation}
\label{eqaution of varphi+ in curved spacetime}
\bar\square\varphi_{+} + m^2\varphi_{+} = \kappa\bar\nabla^\mu(h_{\mu\nu+}\bar\nabla^\nu\bar\phi) - \frac{\kappa}{2}\bar\nabla_{\mu} h_{+}\bar\nabla^\mu\bar\phi,
\end{equation}
\begin{equation}
\label{eqaution of varphi- in curved spacetime}
\bar\square\varphi_{-} + m^2\varphi_{-} = \kappa\bar\nabla^\mu(h_{\mu\nu-}\bar\nabla^\nu\bar\phi) - \frac{\kappa}{2}\bar\nabla_{\mu} h_{-}\bar\nabla^\mu\bar\phi.
\end{equation}
From Eqs.(\ref{eqaution of varphi+ in curved spacetime}) and (\ref{eqaution of varphi- in curved spacetime}), an appropriate source term can be identified, and the solution can consequently be expressed in terms of the Green's function as follows:  
\begin{equation}
\label{solution of varphi+ in curved spacetime}
\varphi_{+} = \varphi_{+}^{(h)} + \int d^4y\sqrt{-\bar g(y)} G_{ret}(x-y) \big(\kappa\bar\nabla^\mu(h_{\mu\nu+}\bar\nabla^\nu\bar\phi)(y) - \frac{\kappa}{2}\bar\nabla_{\mu} h_{+}(y)\bar\nabla^\mu\bar\phi (y)\big),  
\end{equation}
\begin{equation}
\label{solution of varphi- in curved spacetime}
\varphi_{-} = \int d^4y\sqrt{-\bar g(y)} G_{adv}(x-y) \big(\kappa\bar\nabla^\mu(h_{\mu\nu-}\bar\nabla^\nu\bar\phi)(y) - \frac{\kappa}{2}\bar\nabla_{\mu} h_{-}(y)\bar\nabla^\mu\bar\phi (y)\big).  
\end{equation}
Using Eq.(\ref{equation of phi bar in curved spacetime}) and substituting Eqs.(\ref{solution of varphi+ in curved spacetime}) and (\ref{solution of varphi- in curved spacetime}) into the
total action, $S_{\mathrm{tot}(\pm)}=\bigl[S_g+S_{\mathrm{env}}+S_m\bigr]_{(\pm)}$, variation of the total action with respect to $h_{\mu\nu-}$, followed by taking the physical limit, yields the Einstein field equations. Einstein equation at zeroth order is, 
\begin{equation}
\label{einstien field equation at zeroth order}
G^{(0)\mu\nu} + \mathcal{Q}^{(0)\mu\nu}_{eff} = \frac{\kappa^2}{4}T^{(0)\mu\nu}.
\end{equation}
where they are defined respectively as, 
\begin{equation}
G^{(0)\mu\nu} = \bar R^{\mu\nu} - \frac{1}{2}\bar g^{\mu\nu}\bar R,
\end{equation}
\begin{equation}
\label{zeroth order homogeneous q term}
\mathcal{Q}^{(0)\mu\nu}_{eff} =  \frac{\kappa^2}{4}\partial^\mu\bar\phi^{(h)}\partial^\nu\bar\phi^{(h)} - \frac{\kappa^2}{8}\bar g^{\mu\nu}\partial_\alpha\bar\phi^{(h)}\partial^\alpha\bar\phi^{(h)} + \frac{\kappa^2}{8}\bar g^{\mu\nu}m^2\bar\phi^{(h)2}. 
\end{equation}
Where $\bar\phi^{(h)}$ is the solution of Eq.(\ref{equation of phi bar in curved spacetime}) and it can be explicitly calculated using the initial conditions. $G^{(0)\mu\nu}$ and $T^{(0)\mu\nu}$ are the background Einstein tensor and energy-momentum tensor respectively. By taking the covariant divergence of Eq.(\ref{einstien field equation at zeroth order}) with respect to the background metric, we get that the divergence of $\mathcal{Q}^{(0)\mu\nu}_{eff}$ (using Eq.(\ref{equation of phi bar in curved spacetime})) and  $G^{(0)\mu\nu}$ ( by the Bianchi identity) both are zero; this implies that $\bar\nabla_{\mu}T^{(0)\mu\nu} = 0$. So, the background Einstein field equation is conservative in this toy model. The first-order Einstein field equation will be,
\begin{equation}
\label{first order einstein field equation}
G^{(1)\mu\nu} + \mathcal{Q}^{(1)\mu\nu}_{eff} = \frac{\kappa^2}{4}T^{(1)\mu\nu}.  
\end{equation}

$\mathcal{Q}^{(1)\mu\nu}_{eff} = \mathcal{Q}^{(1)\mu\nu} + \mathcal{Q}^{(1)\mu\nu}_{(h)}$ is defined as, 
\begin{equation}
\begin{aligned}
\mathcal{Q}^{(1)\mu\nu} = -\frac{\kappa}{4}\bar\nabla^{\nu}\big[\int d^4y \sqrt{-\bar g}G_{ret}(x-y)
 \big(\kappa(\bar\nabla^{\alpha} h_{\alpha\beta}\bar\nabla^{\beta}\bar{\phi}^{(h)}(y) - \frac{\kappa}{2}(\bar\nabla_{\alpha}h\bar\nabla^{\alpha}\bar\phi^{(h)})(y)\big)\big]\bar\nabla^{\mu}\bar{\phi}^{(h)}
 \\ -\frac{\kappa}{4}\bar\nabla^{\mu}\big[\int d^4y \sqrt{-\bar g}G_{ret}(x-y)
 \big(\kappa(\bar\nabla^{\alpha} h_{\alpha\beta}\bar\nabla^{\beta}\bar{\phi}^{(h)}(y) - \frac{\kappa}{2}(\bar\nabla_{\alpha}h\bar\nabla^{\alpha}\bar\phi^{(h)})(y)\big)\big]\bar\nabla^{\nu}\bar{\phi}^{(h)}
 \\ +\frac{\kappa}{4}\bar\nabla^{\lambda}\big(\big[\int d^4y \sqrt{-\bar g}G_{ret}(x-y)
 \big(\kappa(\bar\nabla^{\alpha} h_{\alpha\beta}\bar\nabla^{\beta}\bar{\phi}^{(h)}(y) - \frac{\kappa}{2}(\bar\nabla_{\alpha}h\bar\nabla^{\alpha}\bar\phi^{(h)})(y)\big)\big]\bar\nabla_{\lambda}\bar{\phi}^{(h)}\big)\bar g^{\mu\nu},
\end{aligned}
\end{equation}
\begin{equation}
\begin{aligned}
\mathcal{Q}^{(1)\mu\nu}_{(h)} = \frac{\kappa^2}{2} h^{\alpha(\nu} \partial_\alpha \bar{\phi}^{(h)} \partial^{\mu)}\bar\phi^{(h)} -  \frac{\kappa^2}{8} h {\partial^\mu }\bar{\phi}^{(h)} \partial^{\nu} \bar{\phi}^{(h)} - \frac{\kappa^2}{8}h^{\alpha\beta}\bar{g}^{\mu\nu}\partial_{\alpha}\bar{\phi}^{(h)}\partial_{\beta}\bar{\phi}^{(h)} \\ -  \frac{\kappa^2}{8}h^{\mu\nu}\partial_{\alpha}\bar{\phi}^{(h)}\partial_{\alpha}\bar{\phi}^{(h)} 
 + \frac{\kappa^2}{16}h\bar{g}^{\mu\nu}\partial_{\alpha}\bar{\phi}^{(h)}\partial^{\alpha}\bar{\phi}^{(h)} 
 + \big ( \frac{\kappa^2}{8}h^{\mu\nu} -\frac{\kappa^2}{16}h\bar{g}^{\mu\nu}\big)m^{2}(\bar{\phi}^{(h)})^2 \\ -\frac{\kappa}{4}\bar\nabla^{\nu}\varphi^{(h)}\bar\nabla^{\mu}\bar{\phi}^{(h)} -\frac{\kappa}{4}\bar\nabla^{\mu}\varphi^{(h)}\bar\nabla^{\nu}\bar{\phi}^{(h)} +\frac{\kappa}{4}\bar\nabla^{\alpha}\big(\varphi^{(h)}\bar\nabla_{\alpha}\bar{\phi}^{(h)})\bar g^{\mu\nu}.
\end{aligned}
\end{equation}
Here $\varphi^{(h)}$ is the homogeneous solution of the free Klien Gordon equation in curved spacetime. Similarly, $T^{(1)\mu\nu}$ and $G^{(1)\mu\nu}$ are the first-order energy-momentum and Einstein tensors, respectively. Here $G^{(1)\mu\nu}$ is, 
\begin{equation}
\begin{aligned}
G^{(1)\mu\nu} = \frac{1}{2}\bigg( \bar\nabla_{\alpha} \bar\nabla^{\alpha}h^{\mu\nu} - (\bar\nabla_{\alpha} \bar\nabla^{\alpha}h)\bar g^{\mu\nu} - 2\overline{\nabla}^{(\mu}
\overline{\nabla}_{|\lambda}
h^{\lambda|\nu)} + \bar\nabla^{\mu} \bar\nabla^{\nu}h + \bar g^{\mu\nu}\bar\nabla_{\alpha} \bar\nabla_{\lambda}h^{\lambda\alpha}\\ + 2\bar R^{\rho\mu\sigma\nu} h_{\rho\sigma}  
+ 2\bar{g}^{(\mu|\sigma}\bar{R}^{\lambda|\nu)}h_{\sigma\lambda}   -  
 \bar{R}^{\mu\nu}h - \bar{R}^{\alpha\beta}h_{\alpha\beta}\bar{g}^{\mu\nu} - \bar{R}\bar{g}^{\mu\rho}\bar{g}^{\nu\sigma}h_{\rho\sigma} + \frac{1}{4}\bar{R}\bar{g}^{\mu\nu}h  \bigg).
\end{aligned}
\end{equation}
The equation describes the propagation of perturbations in the presence of a dynamical gravitational background. The presence of a non-zero $\mathcal{Q}$ term Eq.(\ref{euler lagrange equation with q term}) indicates that the perturbative dynamics exhibits nonconservative behavior. It is important to note that the modified field equation derived here can accommodate both conservative $(\nabla_{\mu}T^{\mu\nu} = 0)$ and nonconservative $(\nabla_{\mu}T^{\mu\nu} \ne 0)$ cases. In contrast, in Rastall gravity a non-zero divergence term is added ad hoc directly at the equation of motion level. Similarly, In Lazo's action-dependent non-conservative gravity model, the non-conservation arising from the geometrical sector can be compensated for by introducing a spacetime-dependent gravitational coupling while imposing the conservation of the matter energy–momentum tensor; however, the present formulation does not adopt either of these assumptions\cite{Lazo:2017udy, Paiva:2021kuk}. Moreover, due to the perturbative nature of our approach the zeroth (background) order dynamics is consistent with standard gravity while the non-conservative dynamics and resulting divergence properties are restricted to first order corrections.
\par
In the absence of matter, when the background metric is Minkowskian, both $G^{(0)\mu\nu}$ and $\mathcal{Q}^{(0)\mu\nu}_{eff}$ are zero. Consequently, Eq.(\ref{equation of phi bar in curved spacetime}) and Eq.(\ref{zeroth order homogeneous q term}) is equal to zero, can be simultaneously satisfied only if \(\bar{\phi}^{(h)}=0\). Such a result is expected because a Minkowski gravitational background corresponds to a vanishing background environment field. In the Minkowski background limit, the \(\mathcal{Q}^{(1)}_{eff}\) contribution disappears from Eq.(\ref{first order einstein field equation}), yielding the standard linearised Einstein equations in vacuum. In contrast, the action-dependent Lagrangian approach exhibits non-conservative effects even in the Minkowski limit in vacuum \cite{Paiva:2021kuk}. Although the introduction of the cosmological constant can lead to a non-trivial background solution for \(\bar{\phi}\), this may result in a non-zero \(\mathcal{Q}^{(1)}_{eff}\) as a result non-conservative dynamics.

%------------------------------------------------
\section{Conclusion}
\label{d}
%------------------------------------------------%

This work develops a first-principles framework for non-conservative theory of gravity using the doubled variables approach developed by Galley, considering a toy model where the gravitational field (system) is assumed to be minimally coupled to a scalar field (environment). By integrating out the scalar field, the gravitational field can be studied as an open system, making it non-conservative. However, direct application of the doubled variables approach to gravity is challenging due to non-trivial coupling terms. To deal with this issue, we first establish that atleast upto first order, the perturbations may be treated independently of the background in this formalism. Applying this perturbed approach to gravity yields the Einstein field equation, augmented by an additional non-conservative term that is history dependent and causal; these essential features make it distinct from other existing models. Our framework requires fewer underlying assumptions compared to other approaches.
\par
Although this framework is generally valid, the perturbative treatment presented in this work is  restricted to studying the non-conservative dynamics of the first order perturbations around a dynamical but not necessarily conservative background field. A non-perturbative treatment would require closed-form solutions of the environment field equations in curved spacetime, and may be explored in the future. The cosmological implications, in particular the construction of non-conservative cosmological models, remains unexplored. 
\par
Among the applications of this framework, one can in turn \textit{prescribe} a nonconservative potential term $\mathcal{K}$ to reproduce known nonconservative models of gravity where non-conservative dynamics is introduced as an ad-hoc term in the equation of motion. This allows for performing Hamiltonian analysis of the degrees of freedom of such models. Moreover, possible extensions include considering an interacting environment field, non-minimal couplings between the gravitational and environmental sectors, etc. These extensions may provide a basis for developing a systematic classical open system formulation of gravity and inflation, analogous to the approaches already established in the quantum regime\cite{Salcedo:2025ezu,Salcedo:2024smn}.
% Appendices
\appendix

\section{Doubling both the background and the perturbations}
\label{appendix}
Earlier in Eq.(\ref{perturbation of phi chi action}), we only doubled the perturbations of the system and the environment fields without doubling their background field. Here we want to investigate what will happen when both the background and the perturbation are doubled. Therefore the action in Eq.(\ref{perturbation of phi chi action}) in $\pm$ representation can be expressed orderwise as, 
\begin{equation}
\begin{aligned}
S^{(0)}_{\pm} = \int d^4x \; \bigg(\partial_{\mu}\bar\phi_{+}\partial^{\mu}\bar\phi_{-} + \partial_{\mu}\bar\chi_{+}\partial^{\mu}\bar\chi_{-} + g\bar\phi_{+}\bar\phi_{-}\bar\chi_{+} + \frac{g}{2}\bar\phi^2_{+}\bar\chi_{-} + \frac{g}{8}\bar\phi^2_{-}\bar\chi_{-}\bigg),
\end{aligned}
\end{equation}
\begin{equation}
\begin{aligned}
S^{(1)}_{\pm} = \int d^4x \; \bigg(\partial_{\mu}\varphi_{-}\partial^{\mu}\bar\phi_{+} +\partial_{\mu}\varphi_{+}\partial^{\mu}\bar\phi_{-} + \partial_{\mu}\psi_{-}\partial^{\mu}\bar\chi_{+} + \partial_{\mu}\psi_{+}\partial^{\mu}\bar\chi_{-} + g\bar\phi_{+}\bar\phi_{-}\psi_{+} + \frac{g}{2}\bar\phi^2_{+}\psi_{-} \\ + \frac{g}{8}\bar\phi^2_{-}\psi_{-} + g\bar\phi_{+}\varphi_{+}\bar\chi_{-} + g\bar\phi_{-}\varphi_{+}\bar\chi_{+} + g\bar\phi_{+}\varphi_{-}\bar\chi_{+} + \frac{g}{4}\bar\phi_{-}\varphi_{-}\bar\chi_{-}\bigg),   
\end{aligned}
\end{equation} 
\begin{equation}
\begin{aligned}
S^{(2)}_{\pm} = \int d^4x \; \bigg(\partial_{\mu}\varphi_{-}\partial^{\mu}\varphi_{+} + \partial_{\mu}\psi_{-}\partial^{\mu}\psi_{+} + g\varphi_{-}\varphi_{+}\bar\chi_{+} + \frac{g}{2}\varphi^2_{+}\bar\chi_{-} + \frac{g}{8}\varphi^2_{-}\bar\chi_{-} \\ + g\bar\phi_{-}\varphi_{+}\psi_{+} + \frac{g}{4}\bar\phi_{-}\varphi_{-}\psi_{-} + g\varphi_{-}\bar\phi_{+}\psi_{+} + g\varphi_{+}\bar\phi_{+}\psi_{-}\bigg).
\end{aligned}
\end{equation}
Upon variation of the $S^{(1)}_{\pm}$ with respect to $\psi_{\mp}$ will give the equation of motion of $\bar\chi_{\pm}$ respectively,
\begin{equation}
\square\bar\chi_{+} = \frac{g}{2}\bar\phi^2_{+} + \frac{g}{8}\bar\phi^2_{-},
\end{equation}
\begin{equation}
\square\bar\chi_{-} = g\bar\phi_{+}\bar\phi_{-}.
\end{equation}
And their Green's function solution are, respectively,
\begin{equation}
\bar\chi_{+} = \bar\chi_{+}^{(h)} + \int d^4y \; G_{ret}(x-y)(\frac{g}{2}\bar\phi^2_{+}(y) + \frac{g}{8}\bar\phi^2_{-}(y)),
\end{equation}
\begin{equation}
\bar\chi_{-} = \int d^4y \; G_{adv}(x-y) ( g\bar\phi_{+}(y)\bar\phi_{-}(y)). 
\end{equation}
Similarly varying the $S^{(2)}_{\pm}$ with respect to $\psi_{\mp}$, we get the equation of motion of $\psi_{\pm}$ respectively,
\begin{equation}
\square\psi_{+} = \frac{g}{4}\varphi_{-}\bar\phi_{-} + g\bar\phi_{+}\varphi_{+},
\end{equation}
\begin{equation}
\square\psi_{-} = g\varphi_{+}\bar\phi_{-} + g\varphi_{-}\bar\phi_{+}.
\end{equation}
Along with the corresponding solutions, 
\begin{equation}
\psi_{+} = \psi_{+}^{(h)} + \int d^4y \; G_{ret}(x-y)\left(\frac{g}{4}\varphi_{-}(y)\bar\phi_{-}(y) + g\bar\phi_{+}(y)\varphi_{+}(y)\right),
\end{equation}
\begin{equation}
\psi_{-} = \int d^4y \; G_{adv}(x-y)(g\varphi_{+}(y)\bar\phi_{-}(y) + g\varphi_{-}(y)\bar\phi_{+}(y)).
\end{equation}
Following the doubled variable formalism in the preceding Sec.\ref{a}, the equation of motion of background and perturbations can be obtained as 
\begin{equation}
\square\bar\phi = g\bar\chi^{(h)}\bar\phi \;+ \frac{g^{2}}{2} \bar\phi\int d^4 y G_{ret}(x-y)\bar\phi^{2}(y),
\end{equation}
\begin{equation}
\square \varphi = g\bar{\chi}^{(h)}\varphi + g{\psi}^{(h)}\bar\phi + \frac{g^{2}{\varphi}}{2}\int d^4 yG_{ret}(x-y)\bar\phi^{2}(y) \; + g^{2}\bar\phi\int d^4 yG_{ret}(x-y)\bar\phi(y)\varphi(y).
\end{equation}
Comparing with Eq.(\ref{equation of phi bar}) and Eq.(\ref{equation of var phi}), it is found that both the above equations are equivalent.   

%------------------------------------------------
% References
%------------------------------------------------

\bibliographystyle{unsrt}
\bibliography{Ref}

\end{document}